\documentclass[runningheads]{llncs}
\usepackage{lmodern}

\usepackage[T1]{fontenc}
\usepackage{graphicx}
\usepackage{amsmath,amssymb}
\usepackage{booktabs}
\usepackage{array}
\newcolumntype{P}[1]{>{\raggedright\arraybackslash}p{#1}}
\usepackage{microtype}
\usepackage{subcaption}
\usepackage{hyperref}
\usepackage{xcolor}

\graphicspath{{figures/}}

\begin{document}

\title{Self-Supervised Open-Set Network Intrusion Detection with Hybrid Masked Spatio-Temporal Transformers}
\titlerunning{Open-Set NIDS with Hybrid Masked Spatio-Temporal Transformers}

\author{Fayssal Bendaoud\inst{1} \and Akila Chiali\inst{1}}
\authorrunning{F. Bendaoud et al.}

\institute{LabRI-SBA Lab., Ecole Superieure en Informatique, 8 Mai 1945, Sidi Bel Abbes, Algeria\\
\email{\{f.bendaoud,a.chiali\}@esi-sba.dz}
}

\maketitle

\begin{abstract}
%Modern network intrusion detection systems still struggle with two coupled problems: the strong class imbalance of operational traffic and the poor recognition of unseen attacks. This paper presents HM-STT, a hybrid masked spatio-temporal transformer for flow-based intrusion detection that uses self-supervised learning to capture the joint evolution of internal packet structures (spatial) and flow sequences (temporal). The evaluation combines pseudo-zero-day families in the standard open-set split and a strict held-out-family benchmark where Botnets is removed from supervised downstream training and evaluated only in test\_ood. On the standard test split, HM-STT reaches current-detection PR-AUC 0.936 and F1 0.855, while unknown-risk detection reaches PR-AUC 0.750 and F1 0.829. On the held-out-family split, unknown-risk ranking remains almost perfect with PR-AUC $\approx$ 1.000, but the strict deployed threshold collapses operational F1 to zero. A relaxed diagnostic threshold restores held-out-family unknown-risk F1 to 0.912, showing that the main limitation is threshold transfer rather than representation failure.
This paper proposes HM-STT, a hybrid masked spatio-temporal transformer for flow-based intrusion detection using self-supervised learning. It addresses class imbalance and the detection of previously unseen attacks by learning spatial and temporal traffic patterns.
On the standard test split, HM-STT achieves a current-detection PR-AUC of 0.936 and F1-score of 0.855.
Unknown-risk detection achieves PR-AUC of 0.750 and F1-score of 0.829. On the strict held-out-family benchmark, unknown-risk ranking remains nearly perfect (PR-AUC $\approx$ 1.000), but the deployed threshold fails to detect unknown attacks (F1 = 0). A relaxed threshold restores F1 to 0.912, indicating that threshold calibration, rather than representation learning, is the main limitation.
\end{abstract}

%======================================================================
\section{Introduction}
%======================================================================
Networks are more and more being attacked, with a 17\% year-per-year increase~\cite{bendaoud2024machine}. Malicious actors employ polymorphic malware and abuse legitimate system tools so that their activity blends with normal traffic~\cite{jordaney2017}, while signature-based Network Intrusion Detection Systems (NIDS) remain blind to zero-day attacks~\cite{buczak2016}. Supervised deep learning faces the bottleneck of labeled data and concept drift~\cite{gama2014}, and high benchmark scores do not guarantee robust unknown-attack routing or threshold transfer under distribution shift.

This paper argues that the solution lies in Self-Supervised Learning (SSL), with network traffic treated as a spatio-temporal signal: ``spatial'' structure within a packet's content and ``temporal'' dependencies across the sequence of packets. Current NIDS face three challenges: dependency on labeled data, inefficient representation (CNNs are biased towards local features, RNNs struggle with long-range dependencies), and lack of generalization across network environments.

This work addresses that gap with HM-STT, a unified flow-based framework that processes short host-session traffic narratives built from 32 consecutive NF-v3 flows.

%======================================================================
\section{Background and Related Work}
%======================================================================
%\subsection{Zero-Day Challenge and Flow-Level Analysis}
Advanced Persistent Threats (APTs) operate over extended temporal windows~\cite{alshamrani2019}, and TLS~1.3 has rendered payload-based Deep Packet Inspection obsolete~\cite{anderson2016}, so NIDS must rely on structural, spatial, and temporal traffic patterns.
Flow-level aggregation is preferred because APTs are rarely identifiable via a single packet; the Enhanced NetFlow version 3 (NF-v3) framework~\cite{luay2025} extracts 53 features spanning the Network, Transport, and Application layers and is used throughout this paper.

%\subsection{Spatio-Temporal Transformers and Self-Supervised Masking}
Two Spatio-Temporal Transformer (STT) architectures were retained as the foundation of HM-STT: an STT for human motion prediction that separates spatial relationships from temporal dynamics~\cite{aksan2020}, and S2TNet~\cite{chen2021}, which models heterogeneous traffic agents with a spatial transformer and their trajectories with a temporal transformer. SSL formulates a pretext task whose supervision is generated from unlabeled data, as in Masked Autoencoders (MAE)~\cite{he2022}. Masked Flow Modeling (MFM) operates in the frequency domain, where low frequencies capture global structure and high frequencies fine detail~\cite{xie2023}.

%\subsection{State of the Art in Transformer-Based NIDS}

Three limitations emerge: (1)~added modules increase complexity, while most papers emphasize offline effectiveness more than latency or memory; (2)~a persistent unseen-attack gap: closed-set models~\cite{wu2022,manocchio2024} do not solve unknown-family routing, and even ThreatFormer-IDS drops from in-distribution AUC-PR 0.956 to held-out-family AUC-PR 0.721~\cite{nayak2026}; (3)~no unified framework jointly models flow-native features, temporal evolution, structural context, and unknown-attack escalation in one decision pipeline.

%======================================================================
\section{Proposed Methodology: HM-STT}
%======================================================================
\subsection{Problem Formulation and Workflow}
HM-STT relies on one shared spatio-temporal backbone and a staged IDS hierarchy. For a host session in chronological order, one input window is
\begin{equation}
X^{(w)}=(x_s,x_{s+1},\dots,x_{s+T-1}),\qquad T=32,\ \Delta=16,
\end{equation}
where $x_t$ is the standardized NF-v3 flow at position $t$, $s$ the start index, $T$ the sequence length and $\Delta$ the stride of overlapping windows. At time step $t$, one flow is decomposed as $x_t=(x_t^{(c)},x_t^{(g)},x_t^{(o)})$, where $x_t^{(c)}\in\mathbb{R}^{40}$ is the continuous block, $x_t^{(g)}$ the nine categorical protocol or context variables, and $x_t^{(o)}$ operational fields used for ordering, provenance and supervision only.

The raw attack labels were consolidated into a family vocabulary. Fuzzers and Exploits/Shellcode are removed from family supervision and redirected to the unknown-risk target inside the standard open-set splits, while Botnets is fully removed from supervised downstream training and reserved for the dedicated test\_ood split.

\subsection{Preprocessing, Hybrid Embedding and Token Fusion}
Invalid values are replaced with zero, and each continuous feature is transformed by a signed logarithm, standardized with train-only statistics $\mu_j,\sigma_j$, and clipped:
\begin{equation}
\tilde{x}_{ij}=\operatorname{sign}(x_{ij})\log(1+|x_{ij}|),\qquad
z_{ij}=\frac{\tilde{x}_{ij}-\mu_j}{\sigma_j},\qquad
z_{ij}^{\text{final}}=\operatorname{clip}(z_{ij},-5,5).
\end{equation}
Flows are regrouped into host sessions by source IP and chronological order, and windows never cross session boundaries. With latent width $d=256$, the continuous branch and each categorical field $k\in\{1,\dots,9\}$ are embedded separately, concatenated, and projected into the common latent space:
\begin{equation}
h_t^{(c)}=W_c x_t^{(c)}+b_c,\qquad
h_t^{(g,k)}=\operatorname{Emb}_k\bigl(x_t^{(g,k)}\bigr),
\end{equation}
\begin{equation}
h_t^{(0)}=W_f\bigl[h_t^{(c)}\,\|\,h_t^{(g,1)}\,\|\cdots\|\,h_t^{(g,9)}\bigr]+b_f,
\end{equation}
where $W_c\in\mathbb{R}^{d\times 40}$.

\subsection{Masked Corruption, Encoder and Foundation Pretraining}
After fusion, a learned positional encoding $p_t$ is added. MAE-style spatial masking replaces a subset of time steps with a learned mask token $m$, and MFM perturbs the sequence in the frequency domain:
\begin{equation}
\tilde{h}_t^{(0)}=
\begin{cases} m, & M_t=1,\\ h_t^{(0)}+p_t, & M_t=0,\end{cases}
\qquad\qquad
\begin{aligned}
H_f&=\mathcal{F}(H),\quad \hat{H}_f=H_f\odot(1-Z),\\
\tilde{H}&=\mathcal{F}^{-1}(\hat{H}_f),
\end{aligned}
\end{equation}
where $M_t\in\{0,1\}$ is the masking indicator, $H$ the sequence of fused tokens, $\mathcal{F}$ the real Fourier transform along the temporal axis and $Z$ a random binary spectral mask. The corrupted sequence is processed by a Transformer encoder with four layers and eight heads, producing $H^{(L)}\in\mathbb{R}^{T\times d}$. A lightweight decoder predicts only the continuous block:
\begin{equation}
\hat{x}_t^{(c)}=W_2\,\phi\bigl(W_1h_t^{(L)}+b_1\bigr)+b_2,
\end{equation}
where $\phi$ is the GELU activation. Pretraining optimizes masked reconstruction without attack-family supervision, with $F_c=40$ and the robust Smooth-L1 loss $\ell_{\text{SL1}}$:
\begin{equation}
\mathcal{L}_{\text{masked}}=\frac{1}{|M|F_c}\sum_{t:M_t=1}\sum_{j=1}^{F_c}\ell_{\text{SL1}}\bigl(\hat{x}^{(c)}_{t,j},x^{(c)}_{t,j}\bigr),
\end{equation}
\begin{equation}
\mathcal{L}_{\text{rec}}=0.85\,\mathcal{L}_{\text{masked}}+0.15\,\mathcal{L}_{\text{full}},
\end{equation}
where $\mathcal{L}_{\text{full}}$ is the same term averaged over the full window to preserve global coherence. For anomaly-aware monitoring, the sequence-level reconstruction score is
\begin{equation}
s=\frac{1}{TF_c}\sum_{t=1}^{T}\sum_{j=1}^{F_c}\bigl(\hat{x}^{(c)}_{t,j}-x^{(c)}_{t,j}\bigr)^2 ,
\end{equation}
which is useful for novelty estimation because benign and malicious windows induce different reconstruction profiles. The masking curriculum progresses from light corruption (MAE 0.10, MFM 0.00) to a hard regime (MAE 0.30--0.35, MFM 0.08--0.10) over 50 epochs.

\subsection{Multitask Fine-Tuning}
The best foundation checkpoint initializes the task-specific heads, and reconstruction is kept as an auxiliary regularizer. The objective is
\begin{equation}
\mathcal{L}_{\text{multi}}=\lambda_{\text{cur}}\mathcal{L}_{\text{cur}}+\lambda_{\text{fam}}\mathcal{L}_{\text{fam}}+\lambda_{\text{fut}}\mathcal{L}_{\text{fut}}+\lambda_{\text{unk}}\mathcal{L}_{\text{unk}}+\lambda_{\text{rec}}\mathcal{L}_{\text{rec}}+\lambda_{\text{reg}}\mathcal{L}_{\text{reg}},
\end{equation}
where the current-attack head uses focal loss (against benign dominance), the family head weighted cross-entropy with label smoothing, the future-warning (10/15-minute horizons) and unknown-risk heads class-weighted BCE-with-logits, $\mathcal{L}_{\text{rec}}$ masked Smooth-L1, and $\mathcal{L}_{\text{reg}}$ penalizes confident family logits on unknown windows. Deployment thresholds are not trained by gradient descent; they are selected on validation and frozen.

\subsection{Hierarchical IDS Decision Logic}
At decision time, a three-tier hierarchy decides whether a window is malicious, tries to assign a known family, and decides whether to escalate it as unknown traffic. The heads output $p_{\text{cur}}=\sigma(z_{\text{cur}})$ and $p_{\text{fam}}(c)=\operatorname{softmax}(z_{\text{fam}})_c$ with $c^*=\arg\max_c p_{\text{fam}}(c)$; the reconstruction score is calibrated into $p_{\text{recon}}=C(s)$ by the benign-validation mapping $C$, and the hybrid unknown-risk score is $p_{\text{unk}}=\max(p_{\text{ood-head}},p_{\text{recon}})$. The decision rule is
\begin{equation}
\text{status}=
\begin{cases}
\text{Benign}, & p_{\text{cur}}<\tau_{\text{cur}},\ p_{\text{unk}}<\tau_{\text{unk}},\\
\text{Novelty Watch}, & p_{\text{cur}}<\tau_{\text{cur}},\ p_{\text{unk}}\ge\tau_{\text{unk}},\\
\text{Known Attack } c^*, & p_{\text{cur}}\ge\tau_{\text{cur}},\ p_{\text{unk}}<\tau_{\text{unk}},\ p_{\text{fam}}(c^*)\ge\tau_{\text{known}},\\
\text{Unknown Attack}, & \text{otherwise},
\end{cases}
\end{equation}
where $\tau_{\text{cur}}$, $\tau_{\text{unk}}$ and $\tau_{\text{known}}$ are the deployed thresholds.

%======================================================================
\section{Experimental Setup}
%======================================================================
The NF-v3 schema of NF-CICIDS2018-v3~\cite{nfcic2018} and NF-UNSW-NB15-v3~\cite{nfunsw} provides 53 flow attributes: 40 continuous variables, 9 categorical variables encoded through embeddings, and 4 fields retained for temporal ordering and session construction. Foundation pretraining runs 50 epochs (batch 512) with AdamW and learning rate $1.5\times10^{-4}$; downstream fine-tuning runs 20 epochs (batch 512) with learning rates $5\times10^{-5}$ (backbone) and $2\times10^{-4}$ (heads), future horizons of 10 and 15 minutes, and loss weights $\lambda_{\text{fam}}=1.5$, $\lambda_{\text{unk}}=1.5$, $\lambda_{\text{fut}}=1.2$, $\lambda_{\text{rec}}=0.25$. After host-session regrouping, the splits contain 15,771,504 flows for train (attack rate 12.79\%, share 70.16\%), 3,650,919 for validation (7.85\%, 16.24\%), 2,847,338 for test (7.63\%, 12.67\%) and 211,192 for test\_ood (98.35\%, 0.94\%), i.e.\ 22,480,953 flows in total (12.14\% attacks).

Validation is used to rank checkpoints and to select the deployed thresholds, which are then frozen and reported on all splits, avoiding test-set tuning. For the current-attack and future-warning heads, the cutoff is $\tau=\arg\max_{t}\text{Precision}(t)$ s.t.\ $\text{Recall}(t)\ge r_{\text{target}}$, with $r_{\text{target}}=0.90$ for current-attack detection and $0.60$ for each future-warning horizon.
The deployed thresholds are $\tau_{\text{cur}}=0.9266$, $\tau_{\text{unk}}=0.4884$ (frozen validation operating point; 0.0033 is tested as a diagnostic OOD override), $\tau_{\text{known}}=0.4013$, $\tau_{10m}=0.1339$ and $\tau_{15m}=0.2201$.

%======================================================================
\section{Experimental Results and Interpretation}
%======================================================================
\subsection{Validation Dynamics and Results Across Splits}
A forward-pass benchmark on the RTX 4050 Laptop GPU gives single-window latency below 2\,ms for the current-attack or family path (1.81\,ms) and below 10\,ms for the hybrid unknown-risk path (9.57\,ms). Checkpoint selection combines current-attack, unknown-risk, known-family acceptance and future-warning quality.
\begin{figure}[tb]
\centering
\begin{subfigure}{0.6\textwidth}\centering
\includegraphics[width=\textwidth]{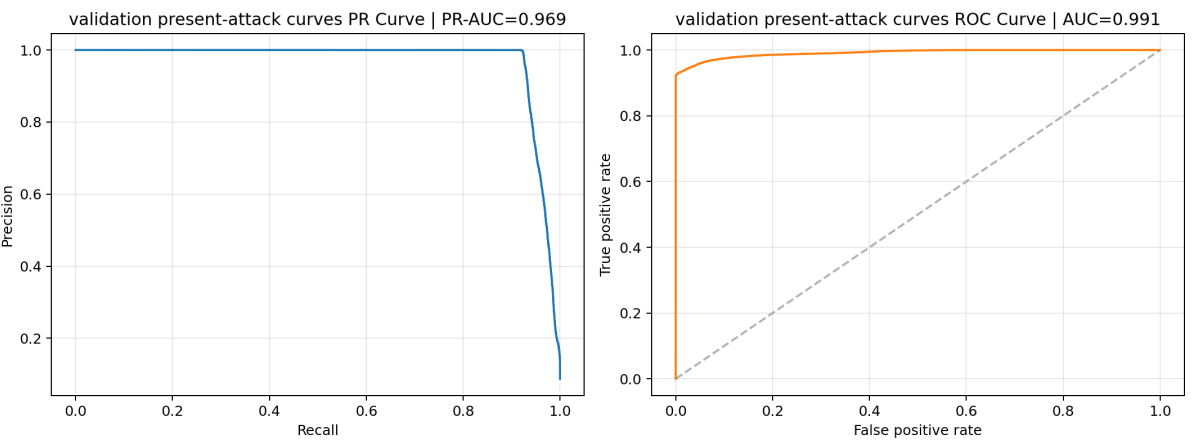}
\caption{Present-attack detection.}
\end{subfigure}\hfill
\begin{subfigure}{0.6\textwidth}\centering
4\includegraphics[width=\textwidth]{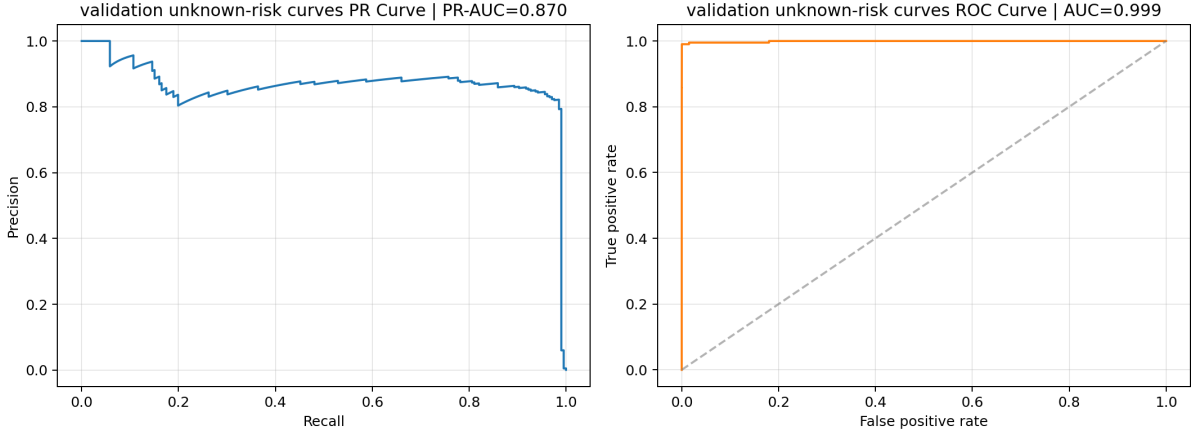}
\caption{Unknown-risk detection.}
\end{subfigure}
\caption{Validation PR and ROC curves in the IDS.}\label{fig:val}
\end{figure}
The validation curves (Fig.~\ref{fig:val}) confirm strong benign-versus-malicious separability before thresholding.
Table~\ref{tab:main} reports the main metrics. Present-attack detection is the strongest task, with PR-AUC of 0.979 (train), 0.969 (validation) and 0.936 (test); the conservative threshold keeps precision essentially perfect and benign false-positive rates near zero, at the cost of lower recall on test. Family attribution is weaker (raw macro F1 0.394 on test, low coverage), because the family branch was designed as a selective high-confidence layer. On test\_ood, PR-AUC $=1.000$ shows that unknown samples are ranked almost perfectly, while F1 $=0.000$ shows that recall collapsed at the frozen threshold.

%\begin{table}[tb]
%\centering
%\caption{Downstream open-set benchmark. The last column uses the relaxed diagnostic threshold $\tau_{\text{unk}}=0.0033$; all other values use the deployed thresholds.}\label{tab:main}
%\scriptsize
%\setlength{\tabcolsep}{4pt}
%\begin{tabular}{@{}lcccccc@{}}
%\toprule
% & Cur. & Cur. & Unk. & Unk.\ F1 & Fam. & Unk.\ F1\\
%Split & PR-AUC & F1 & PR-AUC & (0.4884) & cov. & (0.0033)\\\midrule
%Train & 0.979 & 0.916 & 0.961 & 0.926 & 0.058 & --\\
%Val. & 0.969 & 0.947 & 0.870 & 0.881 & 0.032 & --\\
%Test & 0.936 & 0.855 & 0.750 & 0.829 & 0.049 & 0.726\\
%Test-OOD & 0.969 & 0.000 & 1.000 & 0.000 & -- & 0.912\\
%\bottomrule
%\end{tabular}
%\end{table}

\subsection{Per-Family Metrics on the Standard Test Split}
In Table~\ref{tab:fam}, Infiltration is the strongest family; DoS/DDoS has high PR-AUC and ROC-AUC but near-zero hard-decision recall and F1, i.e.\ DoS windows are ranked correctly but rarely converted into correct labels by the fixed threshold; Analysis/Backdoors is weak in both.

%\scriptsize

\captionof{table}{Raw per-family metrics of the closed-set family head on the standard test split.}\label{tab:fam}
\setlength{\tabcolsep}{2pt}
\begin{tabular}{@{}lrcccccc@{}}
\toprule
Family & Supp. & PR-AUC & ROC-AUC & Prec. & Rec. & F1\\\midrule
Infiltration & 2848 & 0.991 & 0.991 & 0.996 & 0.841 & 0.912\\
Worms/Generic & 348 & 0.895 & 0.929 & 0.801 & 0.879 & 0.838\\
Reconnaissance & 253 & 0.676 & 0.811 & 0.665 & 0.700 & 0.682\\
Web Attacks & 54 & 0.708 & 0.999 & 0.194 & 1.000 & 0.324\\
DoS/DDoS & 10100 & 0.931 & 0.951 & 0.273 & 0.0003 & 0.0006\\
Analysis/Backdoors & 890 & 0.0146 & 0.0673 & 0.0009 & 0.101 & 0.0017\\
\bottomrule
\end{tabular}
%\end{minipage}

\subsection{Held-Out-Family Results on test\_ood}
\begin{figure}[tb]
\centering
\begin{subfigure}[b]{0.49\textwidth}\centering
\includegraphics[width=\textwidth]{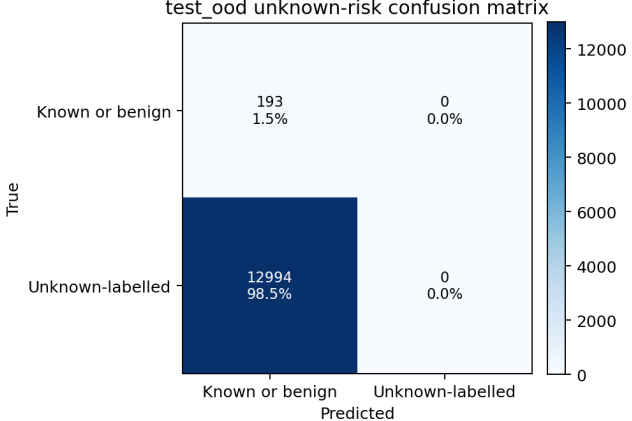}
\caption{Strict.}
\end{subfigure}\hfill
\begin{subfigure}[b]{0.49\textwidth}\centering
\includegraphics[width=\textwidth]{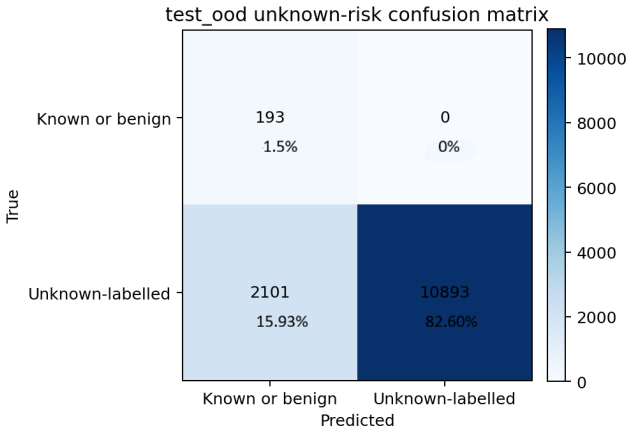}
\caption{Overridden.}
\end{subfigure}
\begin{subfigure}[b]{0.75\textwidth}\centering
\includegraphics[width=\textwidth]{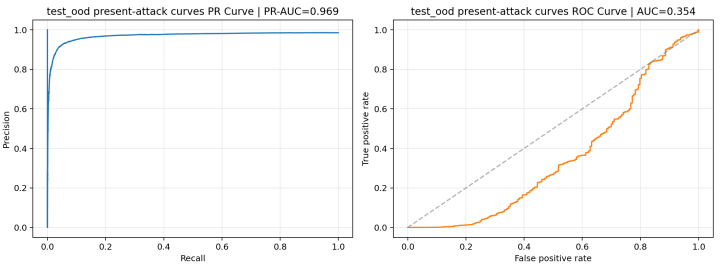}
\caption{Present-attack curves.}
\end{subfigure}
\caption{Results on test\_ood}\label{fig:ood}
\end{figure}

The desired behavior on the held-out family is to recognize this traffic as suspicious. Held-out-family windows still obtain very high ranking scores, but validation thresholds do not transfer to the shifted score distribution: at the checkpoint-selected threshold, the unknown-risk branch predicts almost no positive unknown windows (Fig.~\ref{fig:ood}a). To test whether this stems from representation failure or threshold transfer, only the OOD gate was overridden from $\tau_{\text{unk}}=0.4884$ to $0.0033$. On the standard test split, this increases unknown-risk recall from 0.988 to 0.999, but precision decreases from 0.715 to 0.571 and F1 from 0.829 to 0.726. On test\_ood (Fig.~\ref{fig:ood}b), most truly unknown windows are then escalated correctly while the negative side remains controlled: the failure is threshold transfer under distribution shift, not a loss of unseen-attack signal.

Fig. \ref{fig:ood} shows the results on test \_ood of unknown-risk detection with (a)~the strict checkpoint-selected threshold $\tau_{\text{unk}}=0.4884$ and (b)~the overridden recall-oriented threshold $\tau_{\text{unk}}=0.0033$.
%\subsection{Computational Complexity and Latency}

\subsection{Comparative Positioning Against Selected Baselines}
Table~\ref{tab:cmp} gives the closest directly comparable metrics by task (``--'' when a metric is not reported). For current detection, F1 alone is not sufficient to conclude that HM-STT is less effective than Nayak et al.~\cite{nayak2026}: its high accuracy and perfect precision (no false alarms on benign windows) show effective separation, while recall is lower due to the conservative threshold. Relative to ThreatFormer-IDS~\cite{nayak2026}, HM-STT preserves strong threshold-free ranking on unknown traffic and integrates current detection and novelty routing in one hierarchical architecture.

\begin{table}[tb]
\centering
\caption{Comparison with selected baselines by task.}\label{tab:cmp}
\scriptsize
\begin{tabular}{@{}llcccc@{}}
\toprule
Task & Work & Acc. & F1 & Recall & Prec.\\\midrule
Current detection & Nayak et al.~\cite{nayak2026} & -- & 0.976 & -- & --\\
 & Proposed (test) & 0.977 & 0.855 & 0.747 & 1.000\\\midrule
Zero-day / unseen & Sarhan et al.~\cite{sarhan2021} & -- & -- & 0.924 & --\\
 & Proposed (unknown, test) & 0.997 & 0.829 & 0.988 & 0.715\\
 & Proposed (unknown, test\_ood) & 0.841 & 0.912 & 0.838 & 1.000\\\midrule
Known family & Manocchio et al.~\cite{manocchio2024} & -- & 0.905 & -- & --\\
 & Proposed (raw family, test) & 0.215 & 0.394 & 0.503 & 0.419\\
\bottomrule
\end{tabular}
\end{table}

%======================================================================
\section{Conclusion and Future Work}
%======================================================================
%This paper presented a self-supervised open-set NIDS that keeps the input flow-native, learns a shared traffic representation through masked reconstruction, and reuses that backbone for current attack detection, known-family attribution, unknown-risk routing and future warning. HM-STT is strong on standard test traffic and preserves very strong unknown-risk ranking on a strict held-out-family split; its main weakness is not the absence of a zero-day signal but the instability of frozen thresholds under distribution shift.
%
%Future work includes robust calibration and adaptive threshold selection under open-set transfer; a more mature family-classification branch (class balancing, more discriminative objectives); inter-window flow modeling, e.g.\ with Graph Transformers~\cite{shehzad2024}; and efficiency optimization for edge deployment through reduced depth, token pooling or linear-complexity Mamba-based models~\cite{gu2023}.

This paper introduces HM-STT, a self-supervised open-set NIDS that learns traffic representations through masked reconstruction. It supports attack detection, known-family classification, unknown-risk identification, and early warning. HM-STT achieves strong performance on standard traffic while maintaining high unknown-risk detection capability on held-out attack families. However, its main limitation is threshold instability under distribution shifts.

Future work will focus on robust calibration, improved family classification, and inter-window traffic modeling using Graph Transformers. Finally, model efficiency will be optimized for edge deployment through lightweight architectures.

%======================================================================

\end{document}